\pdfoutput=1
\documentclass[10pt,twocolumn]{article}
\usepackage[letterpaper,margin=0.75in,columnsep=0.25in]{geometry}
\usepackage{amsmath,amssymb,bm,graphicx}
\usepackage[numbers,sort&compress]{natbib}
\usepackage{fancyhdr}
\fancypagestyle{plain}{\fancyhf{}}

\usepackage[colorlinks=true,citecolor=blue,linkcolor=blue,urlcolor=blue]{hyperref}
\graphicspath{{figures/}}
\newcommand{\lb}{\ell_B}
\newcommand{\EC}{E_C}

\newcommand{\psiC}{\Psi_{\mathrm{cyc}}}
\newenvironment{acknowledgments}{\section*{Acknowledgments}}{}

\begin{document}
\title{Exact diagonalization of the \texorpdfstring{$331$, $33311$,}{331, 33311,} and cyclic Halperin states in quantum wells of finite width}
\author{Sankar Das Sarma\\{\small Condensed Matter Theory Center and Joint Quantum Institute,}\\{\small Department of Physics, University of Maryland, College Park, Maryland 20742, USA}}
\date{}
\twocolumn[{\maketitle\begin{center}\begin{minipage}{0.93\textwidth}\small
We use exact diagonalization on the sphere to study the Halperin fractional quantum Hall states of GaAs multilayers, including the finite width of each quantum well. For double wells at half filling we obtain the range of layer separation, well width, and carrier density where the ground state is well described by the $331$ state. For the trilayer sample of a recent experiment reporting a fractional quantum Hall state at filling $5/7$, we find that the ground state at the experimental parameters has a large overlap with the $33311$ state. We also consider a four-component state with cyclic correlations among the components, and find that it has a small overlap with the ground state of four parallel wells, and a large overlap when the first and the last components interact like neighbors.
\end{minipage}\end{center}\vspace{1em}}]

\section{Introduction}
The Halperin wave functions\cite{Halperin1983} generalize the Laughlin state to quantum Hall systems with more than one component, where the components could be spin, valley, or, as in this paper, the layer index of a multilayer structure.\cite{MacDonald1990} A Halperin state is defined by the exponents of the Jastrow factors between electrons in the same layer and between electrons in different layers. Whether a given Halperin state is the ground state depends on the relative strength of the intralayer and interlayer Coulomb interactions, i.e., on the layer separation $d$ in units of the magnetic length $\lb$ and on the width of the individual layers.

The best known example is the $331$ state at total filling $\nu=1/2$ in bilayers, which was predicted theoretically\cite{Yoshioka1989,He1991,He1993,Peterson2010} and observed in double quantum wells\cite{Eisenstein1992} more than thirty years ago. The $331$ state is expected only at intermediate separations. For small $d$ the interaction does not distinguish between the layers, and for large $d$ the system becomes two weakly coupled quarter-filled layers, where composite-fermion liquids and crystals take over.\cite{Scarola2001,Faugno2018} Our goal is to find the range of $d$ and of the well width $w$ where the $331$ state describes the ground state, and to convert the results to carrier density and magnetic field for GaAs double wells, so that they can be compared directly with experiment.

Our second motivation is a recent Princeton experiment\cite{Wang2026} reporting a fractional quantum Hall state at total filling $5/7$ in a GaAs trilayer. The state is interpreted as the $33311$ Halperin state, in which the middle layer has half the density of each side layer and electrons in adjacent layers are correlated. We test this interpretation by calculating the exact ground state for the dimensions of the sample, where the middle well is wider than the side wells, and comparing it with the $33311$ wave function.

Finally, we consider a four-component Halperin state at $\nu=4/5$ in which each component is correlated with two others, so that the correlations form a closed ring $1$--$2$--$3$--$4$--$1$. In a stack of four parallel wells, layers $1$ and $4$ are the farthest apart, so one does not expect such a state there, and our calculation confirms this. The state has a large overlap with the ground state only for a model interaction in which the pair $1$--$4$ interacts in the same way as the other neighboring pairs.

\section{States and Hamiltonian}\label{sec:model}
For electrons on a sphere with spinor coordinates $(u_i,v_i)$, the Halperin wave function for a symmetric integer matrix $K$ is
\begin{equation}
 \Psi_K=\prod_{\alpha}\prod_{i<j\in\alpha}[ij]^{K_{\alpha\alpha}}
 \prod_{\alpha<\beta}\prod_{i\in\alpha,j\in\beta}[ij]^{K_{\alpha\beta}},
 \label{eq:halperin}
\end{equation}
where $[ij]=u_iv_j-v_iu_j$ and $\alpha,\beta$ label the components. The three states of this paper have
\begin{equation}
 K_{331}=\begin{pmatrix}3&1\\1&3\end{pmatrix},\qquad
 K_{33311}=\begin{pmatrix}3&1&0\\1&3&1\\0&1&3\end{pmatrix},
 \label{eq:kmat}
\end{equation}
\begin{equation}
 K_{\mathrm{cyc}}=\begin{pmatrix}3&1&0&1\\1&3&1&0\\0&1&3&1\\1&0&1&3\end{pmatrix}.
 \label{eq:kcyc}
\end{equation}
The filling of component $\alpha$ is $\nu_\alpha=\sum_\beta(K^{-1})_{\alpha\beta}$. This gives $(1/4,1/4)$ for the bilayer, $(2/7,1/7,2/7)$ for the trilayer, and $1/5$ for each of the four components of the cyclic state, so the total fillings are $1/2$, $5/7$, and $4/5$. On the sphere the state with $N_\alpha$ electrons in component $\alpha$ occurs at flux
\begin{equation}
 N_\phi=\sum_\beta K_{\alpha\beta}N_\beta-K_{\alpha\alpha},
 \label{eq:flux}
\end{equation}
which must be the same for all $\alpha$. Our calculations are for $N=6$ and $8$ electrons in the bilayer ($N_\phi=9$ and $13$), for $N=10$ in the trilayer with $4$, $2$, and $4$ electrons in the three layers ($N_\phi=11$), and for $N=8$ in the cyclic state with two electrons per component ($N_\phi=7$).

The electrons are spin polarized and in the lowest Landau level. There is no tunneling between the layers, so the number of electrons in each layer is conserved. Layer $\alpha$ is a square well of width $w_\alpha$ centered at $z_\alpha$, with the density profile of the lowest subband, $\rho_\alpha(z)=(2/w_\alpha)\cos^2[\pi(z-z_\alpha)/w_\alpha]$. The Coulomb interaction between electrons in layers $\alpha$ and $\beta$ enters through the Haldane pseudopotentials
\begin{align}
 \frac{V_m^{\alpha\beta}}{\EC}&=\int_0^\infty dq\,e^{-q^2}L_m(q^2)F_{\alpha\beta}(q),\label{eq:vm}\\
 F_{\alpha\beta}(q)&=\int dz\,dz'\rho_\alpha(z)\rho_\beta(z')e^{-q|z-z'|/\lb},
\end{align}
where $m$ is the relative angular momentum, $q$ is in units of $1/\lb$, $\lb=\sqrt{\hbar/eB}$, and $\EC=e^2/(4\pi\epsilon_0\epsilon_r\lb)$ with $\epsilon_r=12.9$. The form factors $F_{\alpha\beta}$ for square wells are given in Appendix~\ref{app:ff}. For layers of zero width $F_{\alpha\beta}=e^{-q|z_\alpha-z_\beta|/\lb}$. A finite width softens the interaction within a layer at short distance and slightly increases the interaction between layers. In the bilayer the two wells have the same width $w\leq d$, where $d$ is the distance between the centers of the wells.

We diagonalize the Hamiltonian
\begin{equation}
 H=\sum_{\alpha\leq\beta}\,\sum_{i\in\alpha,j\in\beta}\sum_m V_m^{\alpha\beta}P_{ij}(m)
 \label{eq:H}
\end{equation}
on the Haldane sphere,\cite{Haldane1983,HaldaneRezayi1985} where $P_{ij}(m)$ projects the pair $ij$ onto relative angular momentum $m$ and each pair is counted once. We use the planar pseudopotentials of Eq.~(\ref{eq:vm}), and not those of the sphere. We calculate the ground state $\Psi_0$, its total angular momentum $L$, the neutral gap $\Delta_n$, which is the excitation energy of the lowest excited state at the same flux and layer populations, and the overlap $O_K=|\langle\Psi_K|\Psi_0\rangle|^2$ with the Halperin state. We obtain $\Psi_K$ numerically as the unique zero-energy state of the model Hamiltonian which penalizes pairs with $m=1$ in the same component and pairs with $m=0$ in two components with $K_{\alpha\beta}=1$.

\section{Bilayer \texorpdfstring{$331$}{331} state at \texorpdfstring{$\nu=1/2$}{nu=1/2}}\label{sec:bilayer}
\begin{figure*}[t]
\centering
\includegraphics[width=0.8\textwidth]{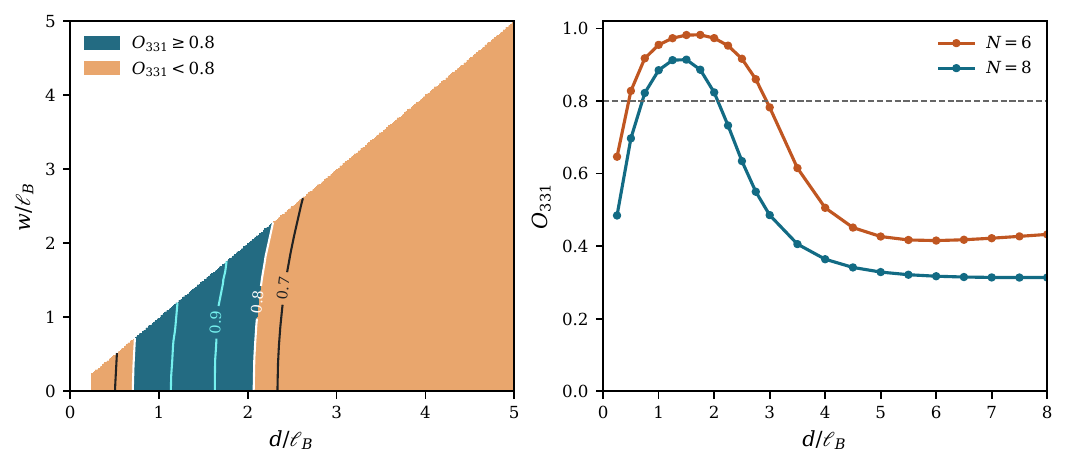}
\caption{Left: the $331$ regime of the bilayer in the plane of layer separation $d$ and well width $w$. In the blue area the overlap with the $331$ state is at least $0.8$ for both $N=6$ and $N=8$; in the orange area it is smaller. The lines are the boundaries for overlaps of $0.7$, $0.8$, and $0.9$. There are no results for $w>d$, where the wells would overlap. Right: overlap with the $331$ state as a function of $d/\ell_B$ for zero width, for $N=6$ and $8$. The dashed line is $0.8$.}
\label{fig:joint}
\end{figure*}

We have diagonalized the bilayer with equal layer populations for $N=6$ and $8$, for $d/\lb$ up to $8$ and all widths $0\leq w\leq d$. The ground state has $L=0$ everywhere, and the results are shown in Fig.~\ref{fig:joint}. The overlap with the $331$ state is large only at intermediate separation. For $N=8$ and zero width it is $0.70$ at $d/\lb=0.5$, goes through a maximum of $0.92$ near $d/\lb=1.4$, and is down to $0.49$ at $d/\lb=3$. The neutral gap is $0.04\,\EC$ at $d/\lb=1$ and $0.03\,\EC$ at $d/\lb=2$. The decrease of the overlap at large $d$ is much faster for $N=8$ than for $N=6$, where the overlap at $d/\lb=3$ is still $0.78$. The larger system therefore gives the smaller $331$ range, and it is the one that determines our upper limit.

We take an overlap of at least $0.8$ for both sizes as our criterion for the $331$ regime. The number $0.8$ is arbitrary, and Fig.~\ref{fig:joint} also shows the boundaries for $0.7$ and $0.9$. With this criterion the $331$ regime is
\begin{align}
 0.7\lesssim d/\lb&\lesssim2.1\quad(w=0),\nonumber\\
 0.7\lesssim d/\lb&\lesssim2.3\quad(w=d).
 \label{eq:region}
\end{align}
The neutral gap is above $0.005\,\EC$ throughout this regime. The effect of the well width is modest. It moves the upper limit from $2.1$ to $2.3$ as $w$ goes from zero to $d$, and it hardly affects the lower limit. Thick wells help the $331$ state at the larger separations: at $d/\lb=2$ the $N=8$ overlap increases from $0.82$ at $w=0$ to $0.87$ at $w=d$, whereas at $d/\lb=1$ it decreases slightly. In the $331$ regime the entanglement spectrum of the $N=8$ ground state has the level counting of the $331$ state, and the entanglement gap, like the overlap, is largest at intermediate separation, near $d/\lb=1.25$ (Appendix~\ref{app:es}).

\begin{figure*}[t]
\centering
\includegraphics[width=0.92\textwidth]{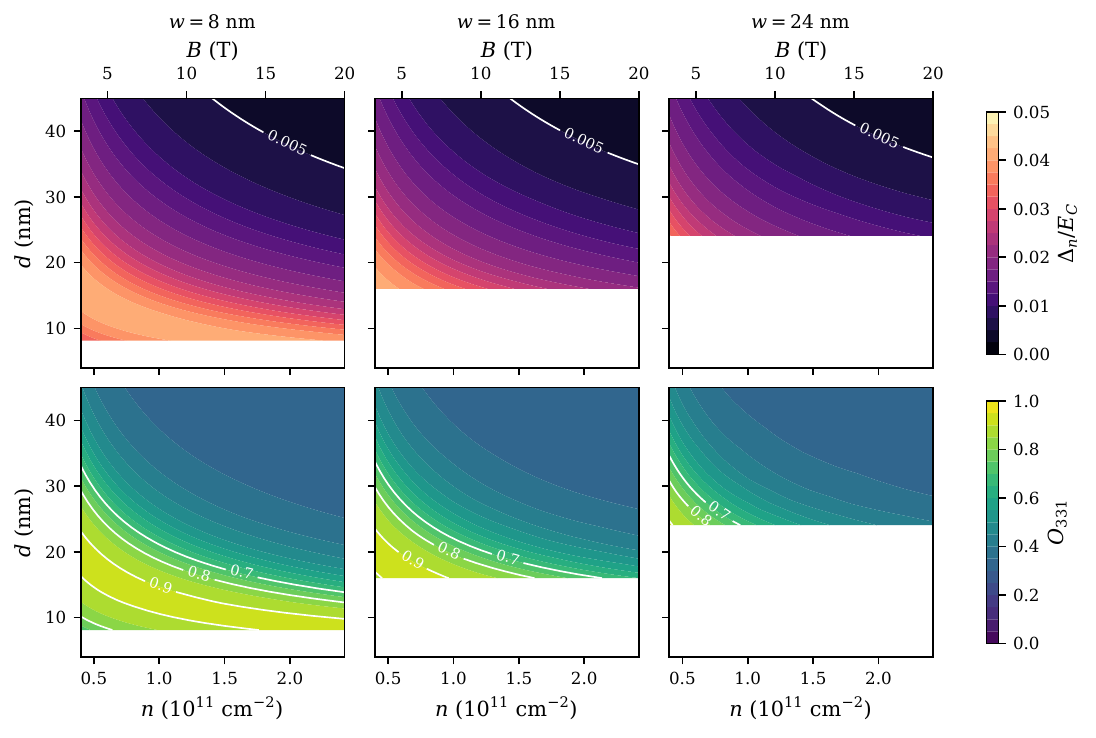}
\caption{Neutral gap (top row) and overlap with the $331$ state (bottom row) for $N=8$ as functions of the total density and the distance $d$ between the centers of the wells, for well widths $w=8$, $16$, and $24$ nm. The white lines are the gap $0.005E_C$ in the top row and overlaps of $0.7$, $0.8$, and $0.9$ in the bottom row. The top axis is the magnetic field at $\nu=1/2$, up to $20$ T. The white areas at the bottom have $d<w$.}
\label{fig:density}
\end{figure*}

For comparison with experiment it is more useful to have the $331$ regime in terms of the total density $n$. At $\nu=1/2$, with $n_{11}=n/10^{11}\,\mathrm{cm}^{-2}$,
\begin{equation}
 B=8.27\,n_{11}\ \mathrm{T},\qquad \frac{d}{\lb}=0.112\,d[\mathrm{nm}]\sqrt{n_{11}},
 \label{eq:conv}
\end{equation}
and $\EC/k_B=50.5\sqrt{B[\mathrm T]}$ K. In a given sample $d$ and $w$ are fixed, and changing the density moves the system along a straight line through the origin in the left panel of Fig.~\ref{fig:joint}. Figure~\ref{fig:density} shows the gap and the overlap as functions of density and $d$ for wells of width $8$, $16$, and $24$ nm, for fields up to $20$ T. As an example, a double well with $d=15$ nm and $w=7.5$ nm is in the $331$ regime for densities between $0.17$ and $1.6\times10^{11}\,\mathrm{cm}^{-2}$, which is between $1.4$ and $13$ T.

We have also looked at the effect of a bias between the two layers. Since there is no tunneling, a bias $\Delta_v$ only shifts the energy of the sector with $N/2+k$ and $N/2-k$ electrons in the two layers by $-k\Delta_v$, and the neutralizing background energy does not depend on $k$ for identical layers. The balanced ground state, and with it the overlap with the $331$ state, does not change at all until the bias reaches $\Delta_{v,c}=\min_{k\geq1}[E_0(k)-E_0(0)]/k$, where $E_0(k)$ is the lowest energy in sector $k$. At this bias electrons move from one layer to the other. For $d/\lb=1$ and $w=0$ we find $\Delta_{v,c}=0.059\,\EC$ for $N=6$ and $0.054\,\EC$ for $N=8$, and in both cases it is a single electron that is transferred.

\section{Trilayer \texorpdfstring{$33311$}{33311} state at \texorpdfstring{$\nu=5/7$}{nu=5/7}}\label{sec:trilayer}
The Princeton sample\cite{Wang2026} has three GaAs wells separated by $55$ \AA{} AlAs barriers. The two side wells are $132$ \AA{} wide and the middle well is $158$ \AA{} wide, so the distance between the centers of adjacent wells is $d=200$ \AA. The $5/7$ state is observed at a total density of $1.34\times10^{11}\,\mathrm{cm}^{-2}$, where $B=7.76$ T, $d/\lb=2.17$, and $\EC/k_B=141$ K. We use a square-well profile for each of the three wells with its actual width, and we keep the Coulomb interaction between all pairs of layers, including the two side layers, which are $2d$ apart.

The $33311$ state has twice as many electrons in each side layer as in the middle layer. The measured ratio is $1.26$ at low field, and the authors argue that it is close to $2$ at $\nu=5/7$.\cite{Wang2026} We take the $2:1:2$ distribution as given and do the calculation for $N=10$, with $4$, $2$, and $4$ electrons in the three layers. The $L_z=0$ sector of the Hilbert space has $6.6\times10^5$ states.

We find that the ground state has $L=0$, and that
\begin{equation}
 O_{33311}=0.91,\qquad\Delta_n=0.017\,\EC=2.4\ \mathrm K.
 \label{eq:tri}
\end{equation}
The entanglement spectrum of the ground state has the level counting of the $33311$ state, with an entanglement gap which decreases with increasing $d/\lb$ (Appendix~\ref{app:es}). We conclude that the $33311$ state is a good description of the ground state of the trilayer at the experimental parameters. The finite width of the wells matters little here. For layers of zero width at the same $d$ the overlap is $0.90$ and the gap is $5\%$ smaller.

\begin{figure*}[t]
\centering
\includegraphics[width=0.8\textwidth]{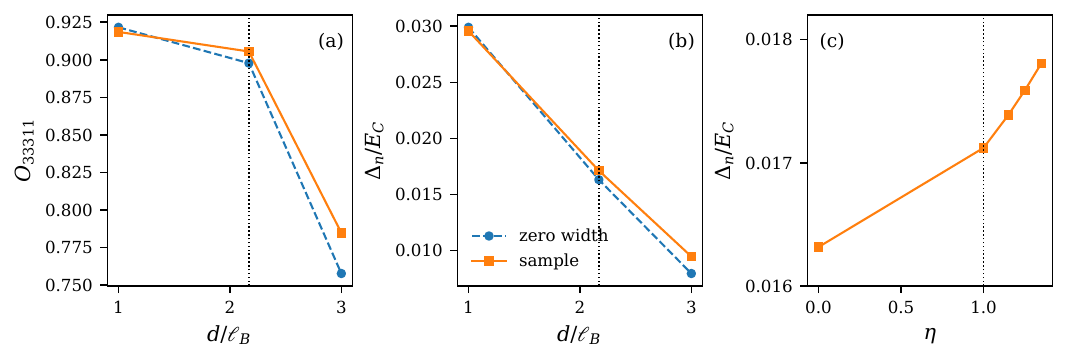}
\caption{Results for the trilayer with $N=10$ and $4$, $2$, and $4$ electrons in the three layers. (a) Overlap with the $33311$ state and (b) neutral gap as functions of $d/\ell_B$ at fixed $d=200$ \AA, for the well widths of the sample (solid lines) and for layers of zero width (dashed lines). The vertical dotted line is the experimental density. (c) Neutral gap at the experimental density when both well widths are multiplied by $\eta$ at fixed $d$; $\eta=1$ is the actual sample and $\eta=0$ is zero width.}
\label{fig:tri}
\end{figure*}

Figure~\ref{fig:tri} shows what happens when $d/\lb$ is changed by changing the density at fixed $d=200$ \AA. The overlap is $0.92$ at $d/\lb=1$ and falls to $0.78$ at $d/\lb=3$. The gap in units of $\EC$ decreases with increasing $d/\lb$, but $\EC$ itself increases as $\sqrt B$, and as a result the gap in kelvin changes much less: it is $1.9$ K at $d/\lb=1$ ($1.65$ T), $2.4$ K at the experimental density, and $1.8$ K at $d/\lb=3$ ($14.8$ T). We have also made the wells wider at fixed $d$, multiplying both widths by a factor $\eta$ up to $1.35$, at which point the barriers have almost disappeared. The gap increases slowly with $\eta$ and is $4\%$ larger at $\eta=1.35$ than in the actual sample.

The experiment reports an energy scale of $0.73$ K from the temperature dependence of the longitudinal resistance at $\nu=5/7$.\cite{Wang2026} Our neutral gap is about three times larger. The two quantities are not the same: the experimental number is obtained from the resistance normalized to a temperature-dependent background, and transport involves charged excitations in the presence of disorder.\cite{Morf2002}

\begin{figure*}[t]
\centering
\includegraphics[width=0.85\textwidth]{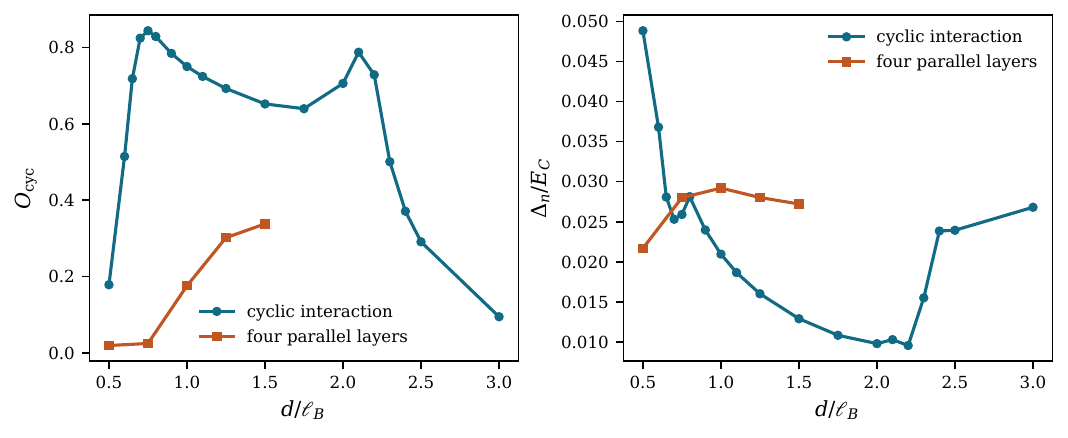}
\caption{Four-component system with $N=8$ and layers of zero width. Left: overlap of the ground state with the cyclic state for the cyclic interaction of Eq.~(\ref{eq:cyc}) and for four parallel layers at $0$, $d$, $2d$, and $3d$, as functions of $d/\ell_B$. Right: the corresponding neutral gaps. The parallel-layer results are for $d/\ell_B\leq1.5$.}
\label{fig:cyc}
\end{figure*}

\section{Cyclic four-component state at \texorpdfstring{$\nu=4/5$}{nu=4/5}}\label{sec:cyclic}
The four-component state $\psiC$ is defined by $K_{\rm cyc}$ in Eq.~(\ref{eq:kcyc}). Each component is correlated, with $K_{\alpha\beta}=1$, with two of the other three components and has $K_{\alpha\beta}=0$ with the remaining one. With the numbering of Eq.~(\ref{eq:kcyc}) the correlated pairs are $12$, $23$, $34$, and $41$, and they form a closed ring. We use $N=8$, which is two electrons per component, at $N_\phi=7$.

Consider first four identical parallel layers at $z=0$, $d$, $2d$, and $3d$. The overlap of the ground state with $\psiC$ is then small. It is $0.02$ at $d/\lb=0.75$ and rises to $0.34$ at $d/\lb=1.5$, the largest separation we have calculated (Fig.~\ref{fig:cyc}). This is to be expected, because layers $1$ and $4$ are $3d$ apart and interact only weakly, whereas $\psiC$ treats the pair $1$--$4$ on the same footing as the nearest-neighbor pairs.

We next consider a model interaction which has the cyclic symmetry of $\psiC$:
\begin{align}
 V_m^{12}&=V_m^{23}=V_m^{34}=V_m^{41}=V_m(d),\nonumber\\
 V_m^{13}&=V_m^{24}=V_m(2d),
 \label{eq:cyc}
\end{align}
where $V_m(s)$ is the pseudopotential for two layers a distance $s$ apart. The only difference from the four parallel layers is that the pair $1$--$4$ now interacts as if it were at distance $d$ and not $3d$. No arrangement of parallel layers has this interaction. With Eq.~(\ref{eq:cyc}) the ground state at $d/\lb=0.75$ has $L=0$, an overlap of $0.84$ with $\psiC$, compared with $0.02$ for the parallel layers, and a neutral gap of $0.026\,\EC$. The overlap stays between $0.64$ and $0.84$ for $d/\lb$ from $0.75$ to $2.2$, with a second maximum near $d/\lb=2.1$ where the gap is only about $0.01\,\EC$, and it is small at $d/\lb=0.5$ and at $d/\lb=3$. Giving the layers a finite width, up to $w=0.9d$, does not change the overlap at $d/\lb=0.75$.

The filling $4/5$ is also that of the particle-hole conjugate of the $1/5$ Laughlin state. The two states are topologically different. The cyclic state has $\det K=45$ and four edge modes moving in the same direction, while the conjugate Laughlin state has $K=\mathrm{diag}(1,-5)$ and two counterpropagating edge modes.\cite{WenZee1992}

\section{Conclusions}\label{sec:conclusions}
We have studied three Halperin states in GaAs multilayers by exact diagonalization, including the finite width of the quantum wells. For the bilayer at $\nu=1/2$ the $331$ state describes the ground state for layer separations between about $0.7$ and $2.1$ magnetic lengths, and up to $2.3$ magnetic lengths for the thickest wells. We have given this regime in terms of the well width, the distance between the wells, and the density, so that it can be used directly in choosing sample parameters. Our calculations are for small systems with fixed layer populations, and we have not studied the states which compete with the Halperin states at larger separations. For the Princeton trilayer the ground state at the experimental dimensions and density has an overlap of $0.91$ with the $33311$ state and a neutral gap of $2.4$ K, which supports the interpretation of the observed $5/7$ state as the $33311$ state. In both systems the well width plays only a minor role, and the important parameter is the layer separation in units of the magnetic length. The cyclic four-component state at $\nu=4/5$ has a small overlap with the ground state of a stack of four parallel wells. The overlap becomes large when the first and the last components interact like neighbors, an interaction which no arrangement of parallel layers provides.

\begin{figure*}[t]
\centering
\includegraphics[width=0.92\textwidth]{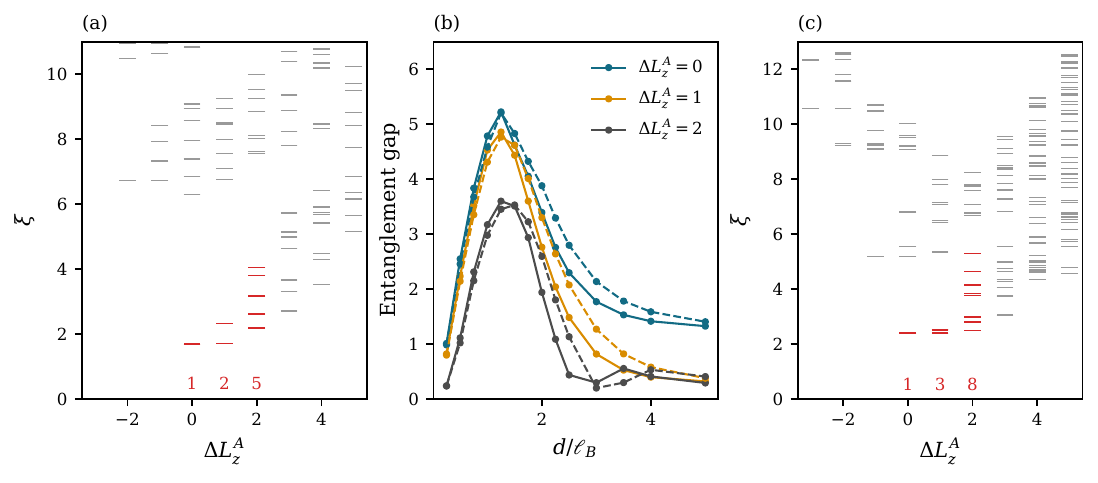}
\caption{Orbital entanglement spectra. $\Delta L_z^A$ is $L_z^A$ measured from the lowest sector in which the Halperin state has a level. In each of the sectors $\Delta L_z^A=0$, $1$, and $2$ the lowest $n$ levels are in red, where $n$ (given at the bottom) is the number of levels of the Halperin state in that sector. The entanglement gap is the difference in $\xi$ between the highest red level and the next level. (a) Bilayer, $N=8$, zero width, $d/\ell_B=1.5$, with two electrons of each layer in $A$. (b) Entanglement gap of the bilayer, $N=8$, in the three sectors as a function of $d/\ell_B$, for $w=0$ (solid lines) and $w=d$ (dashed lines). (c) Trilayer, $N=10$, at the dimensions and density of the sample, with $2$, $1$, and $2$ electrons of the three layers in $A$. The gaps in the three sectors are $2.8$, $2.8$, and $1.4$ ($2.7$, $2.7$, and $1.3$ for zero width). At fixed $d$ and the well widths of the sample they are $4.7$, $4.8$, and $2.5$ at $d/\ell_B=1$ and $1.8$, $1.8$, and $0.6$ at $d/\ell_B=3$.}
\label{fig:es}
\end{figure*}

\begin{acknowledgments}
This work is supported by the Laboratory for Physical Sciences. The author takes full responsibility, and the work received AI assistance from both Anthropic Claude Fable 5 and OpenAI GPT Astra 6 models with extensive crosschecking.
\end{acknowledgments}

\appendix
\section{Form factors for square wells}\label{app:ff}
For two wells of width $w$ whose centers are $d\geq w$ apart, with $x=d/\lb$ and $y=w/\lb$, the interlayer form factor is $F_{12}(q)=e^{-qx}A(q,y)^2$, where
\begin{align}
 A(q,y)&=\int_{-y/2}^{y/2}\frac{2\,ds}{y}\cos^2\!\frac{\pi s}{y}\,e^{qs}\nonumber\\
 &=\frac{2\sinh(qy/2)}{qy}\frac{(2\pi)^2}{(qy)^2+(2\pi)^2}.
\end{align}
For wells of different widths $A(q,y)^2$ is replaced by $A(q,y_1)A(q,y_2)$. The intralayer form factor is
\begin{align}
 F_{11}(q)&=2\int_0^yds\,C_y(s)e^{-qs},\\
 C_y(s)&=\frac{(y-s)\left[1+\tfrac12\cos\tfrac{2\pi s}{y}\right]+\tfrac{3y}{4\pi}\sin\tfrac{2\pi s}{y}}{y^2},
\end{align}
where $C_y(s)$ is the autocorrelation function of the density profile. For zero width $V_m^{11}/\EC=\Gamma(m+\tfrac12)/(2\,m!)$.

\section{Entanglement spectra}\label{app:es}
We have calculated the orbital entanglement spectra\cite{LiHaldane2008} of the ground states. The orbitals of each layer are divided at the equator of the sphere into two halves, $A$ and $B$, and $\xi=-\ln\lambda$, where $\lambda$ are the eigenvalues of the reduced density matrix of $A$ in the sector with half of the electrons of each layer in $A$, normalized to unit trace in this sector. The levels are labeled by the angular momentum $L_z^A$ of $A$, measured from the lowest sector in which the Halperin state has a level ($\Delta L_z^A=0$). In the sectors $\Delta L_z^A=0$, $1$, and $2$ the ground states of Secs.~\ref{sec:bilayer} and \ref{sec:trilayer} have the same number of low-lying levels as the Halperin states, $1$, $2$, $5$ for the bilayer and $1$, $3$, $8$ for the trilayer, separated from the higher levels by an entanglement gap (Fig.~\ref{fig:es}). These are the level countings of two and of three chiral bosons, except that the third number for the trilayer is $8$ and not $9$ because of the finite size.

\end{document}